\documentclass[aps,prd,reprint,amsmath,amssymb,superscriptaddress,floatfix]{revtex4-2}

\usepackage{graphicx}
\usepackage{bm}
\usepackage{booktabs}
\usepackage{needspace}
\usepackage[caption=false]{subfig}
\usepackage{hyperref}
\hypersetup{hidelinks}
\graphicspath{{figures/}}

\begin{document}

\title{Enhanced Angular Reconstruction with Deep Learning in LHAASO-KM2A}

\author{Chenyuan Xu}
\thanks{These authors contributed equally to this work.}
\affiliation{Research Center for Computational Earth and Space Science, Zhejiang Laboratory, 311121 Hangzhou, Zhejiang, China}

\author{Xiangting Liu}
\thanks{These authors contributed equally to this work.}
\affiliation{Institute of High Energy Physics, Chinese Academy of Sciences, 19B Yuquan Road, Shijingshan District, Beijing 100049, China}
\affiliation{University of Chinese Academy of Sciences, 19B Yuquan Road, Shijingshan District, Beijing 100049, China}

\author{Zhe Li}
\affiliation{Institute of High Energy Physics, Chinese Academy of Sciences, 19B Yuquan Road, Shijingshan District, Beijing 100049, China}
\affiliation{Tianfu Cosmic Ray Research Center, 610000 Chengdu, Sichuan, China}

\author{Xiaopeng Zhang}
\email{zhangxp@ihep.ac.cn}
\affiliation{Institute of High Energy Physics, Chinese Academy of Sciences, 19B Yuquan Road, Shijingshan District, Beijing 100049, China}
\affiliation{Tianfu Cosmic Ray Research Center, 610000 Chengdu, Sichuan, China}

\author{Yunxiang Bai}
\affiliation{Institute of High Energy Physics, Chinese Academy of Sciences, 19B Yuquan Road, Shijingshan District, Beijing 100049, China}
\affiliation{Tianfu Cosmic Ray Research Center, 610000 Chengdu, Sichuan, China}

\author{Songzhan Chen}
\affiliation{Institute of High Energy Physics, Chinese Academy of Sciences, 19B Yuquan Road, Shijingshan District, Beijing 100049, China}
\affiliation{Tianfu Cosmic Ray Research Center, 610000 Chengdu, Sichuan, China}

\author{Zhi Wang}
\affiliation{Research Center for Computational Earth and Space Science, Zhejiang Laboratory, 311121 Hangzhou, Zhejiang, China}

\author{Chang Liu}
\affiliation{Research Center for Computational Earth and Space Science, Zhejiang Laboratory, 311121 Hangzhou, Zhejiang, China}

\begin{abstract}
Very-high-energy (VHE) and ultrahigh-energy (UHE) gamma-ray observations probe cosmic-ray acceleration, and the performance of ground-based extensive-air-shower (EAS) arrays depends critically on arrival-direction reconstruction. Although machine learning has been widely used for event classification, systematic investigations of direction reconstruction remain less common. We develop a GNNTransformer for LHAASO-KM2A direction reconstruction from TeV to PeV energies. Using the same detector-level inputs as the conventional reconstruction, our model achieves the best final angular resolution and convergence among the tested architectures. For gamma-ray showers, the 68\% containment angular resolution improves by 22.1--30.6\% over the reconstructed-energy range of 4--1000~TeV. The model also improves proton reconstruction and shows no appreciable directional bias for either gamma rays or protons. The resulting relative point-source sensitivity improvement is approximately 28--34\% in the principal LHAASO source-analysis bands. These results indicate that improved directional reconstruction can enhance the significance of sources within the current analysis region and may enable the source-analysis zenith-angle limit to be extended from $50^\circ$ to $60^\circ$ above 25~TeV, including parts of the Galactic-center region. We document the key model-design and training choices as a reference for related EAS reconstruction tasks.

\end{abstract}

\maketitle

\section{Introduction}
\label{sec:introduction}

Very-high-energy (VHE) and ultrahigh-energy (UHE) gamma rays are closely related to the origin of cosmic rays. Interactions of accelerated hadrons with surrounding matter produce secondary mesons, whose decays can generate gamma rays. Unlike charged cosmic rays, gamma rays are not deflected by Galactic magnetic fields, so their arrival directions allow astronomical sources to be identified and studied \cite{Kelner2006,Blasi2013,Gabici2019}.

Ground-based gamma-ray experiments employ several complementary detection techniques. Imaging atmospheric Cherenkov telescopes include the High Energy Stereoscopic System (H.E.S.S.) and the Cherenkov Telescope Array (CTA) \cite{Hinton2004HESS,Acharya2013CTA}. Wide-field water-Cherenkov arrays include the High Altitude Water Cherenkov (HAWC) Observatory and the Water Cherenkov Detector Array (WCDA) of the Large High Altitude Air Shower Observatory (LHAASO) \cite{Abeysekara2017Crab,Aharonian2021WCDA}. Particle-detector extensive-air-shower (EAS) arrays include the Tibet AS$\gamma$ experiment and LHAASO's Kilometer Square Array (KM2A) \cite{Amenomori2009Tibet,LHAASOInstrument2022}. Among ground-based extensive-air-shower arrays, KM2A extends gamma-ray observations to the highest energies. LHAASO has published a gamma-ray source catalog above 25~TeV \cite{Cao2024Catalog} and detected photons exceeding 1~PeV \cite{LHAASO2021PeV}.

Ground-based EAS arrays such as KM2A measure secondary particles generated when a high-energy primary enters the atmosphere. Gamma rays generate electromagnetic cascades through pair production and bremsstrahlung, whereas hadron-induced showers also contain penetrating muons produced in meson decays. Reconstructing the incident direction from the spatial, charge, and timing information of these secondary particles is essential for source analysis. Together with gamma--hadron discrimination, precise direction reconstruction improves point-source observations: a narrower point-spread function (PSF) reduces the background inside a source region and enhances source localization, separation, and sensitivity \cite{Aharonian2021KM2A,Cao2024FullArray,Aharonian2021WCDA}.

Machine learning (ML) has naturally become an important tool in particle and astroparticle physics \cite{Radovic2018,Baldi2014,Guest2018}. In EAS experiments it has mainly been applied to gamma--hadron classification. Examples include HAWC background-rejection studies \cite{Alfaro2022HAWC} and a Crab Nebula analysis in which improved performance was demonstrated on experimental data \cite{Alfaro2025ML}; ML-based gamma--hadron separation has also been investigated for LHAASO-KM2A \cite{KM2AML2024}. Direction regression has received less systematic attention, although preliminary work exists for HAWC and for KM2A iron showers \cite{Watson2023HAWC,Zeng2025IronDirection}. In particular, detailed comparisons of network architectures, training choices, and implications for gamma-ray source analysis are still relatively limited.

To address these gaps, this work makes three contributions:
\begin{enumerate}
  \item We develop a GNNTransformer for KM2A direction reconstruction using the same original detector observables as the conventional method. It gives stable angular-resolution improvements and achieves the best convergence and final performance among the tested architectures. We also examine in detail the important model-design and training choices.
  \item We verify that the final model improves gamma-ray angular resolution by 22.1--30.6\% over 4--1000~TeV. The same model directly generalizes to proton showers, improving their resolution by 4.9--33.5\% in the corresponding reconstructed-energy bins. The reconstructed directions show no appreciable bias for either species, with potential benefits for gamma-ray source analysis, cosmic-ray anisotropy, and Moon-shadow measurements.
  \item We evaluate the zenith-angle dependence and its impact on sky-dependent relative point-source sensitivity. Within the main LHAASO source-analysis ranges, the estimated sensitivity improvement is approximately 28--34\%. This may help marginal sources reach discovery significance. In particular, for 25--100~TeV events the improved reconstruction may extend the present source-analysis zenith-angle limit from $50^\circ$ to $60^\circ$, bringing part of the Galactic-center region into reach.
\end{enumerate}

We hope the methodological details presented here will be useful for related direction-reconstruction tasks in EAS experiments.

\section{The LHAASO-KM2A Experiment and Simulated Data}
\label{sec:km2a_mc}

\subsection{The LHAASO-KM2A Experiment}
\label{sec:km2a}

LHAASO is located at Haizi Mountain in Daocheng, Sichuan Province, China, at an altitude of approximately 4410~m above sea level. It is a hybrid observatory consisting of KM2A, WCDA, and the Wide Field-of-View Cherenkov Telescope Array (WFCTA) \cite{Cao2019Intro,LHAASOInstrument2022}. KM2A covers approximately $1.3~\mathrm{km}^{2}$ and contains 5216 electromagnetic particle detectors (EDs) and 1188 muon detectors (MDs), with characteristic spacings of approximately 15 and 30~m, respectively \cite{LHAASOInstrument2022,Cao2024FullArray,Cao2025Quality}.

The ED array samples the electromagnetic component of an air shower. Each ED is a plastic-scintillator detector that measures the particle signal and arrival time, so the spatial, charge, and timing distributions of fired EDs provide the main information for reconstructing the shower geometry and incoming direction \cite{Zhao2014ED,Aharonian2021ED}. The MD array consists of water-Cherenkov detectors buried beneath approximately 2.5~m of soil. The overburden suppresses the electromagnetic component while allowing penetrating muons to reach the detector \cite{Zuo2015MD,LHAASOInstrument2022}. Consequently, the sparse muon content of gamma-ray showers provides strong discrimination against the hadronic cosmic-ray background \cite{Aharonian2021KM2A,Cao2024FullArray}.

\begin{figure*}[t!]
    \centering
    \subfloat[MC gamma example]{\includegraphics[width=0.485\linewidth]{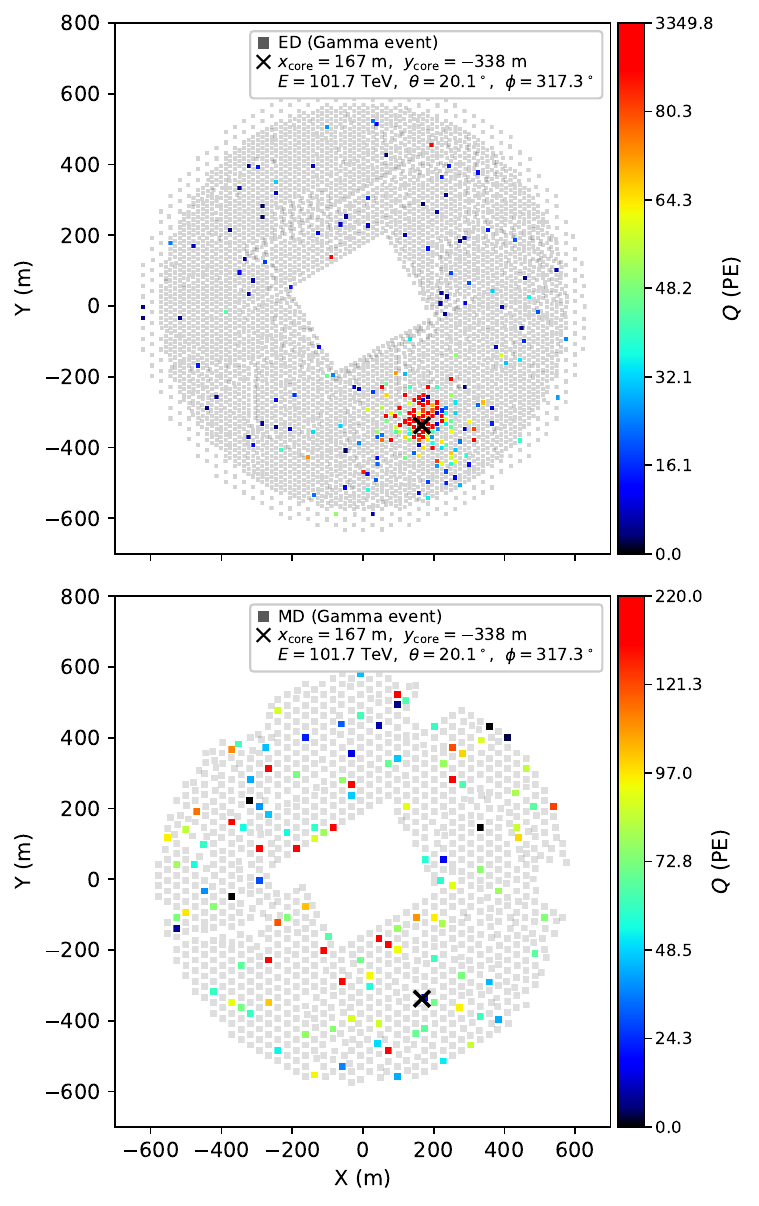}}\hspace{0.006\linewidth}%
    \subfloat[MC proton example]{\includegraphics[width=0.485\linewidth]{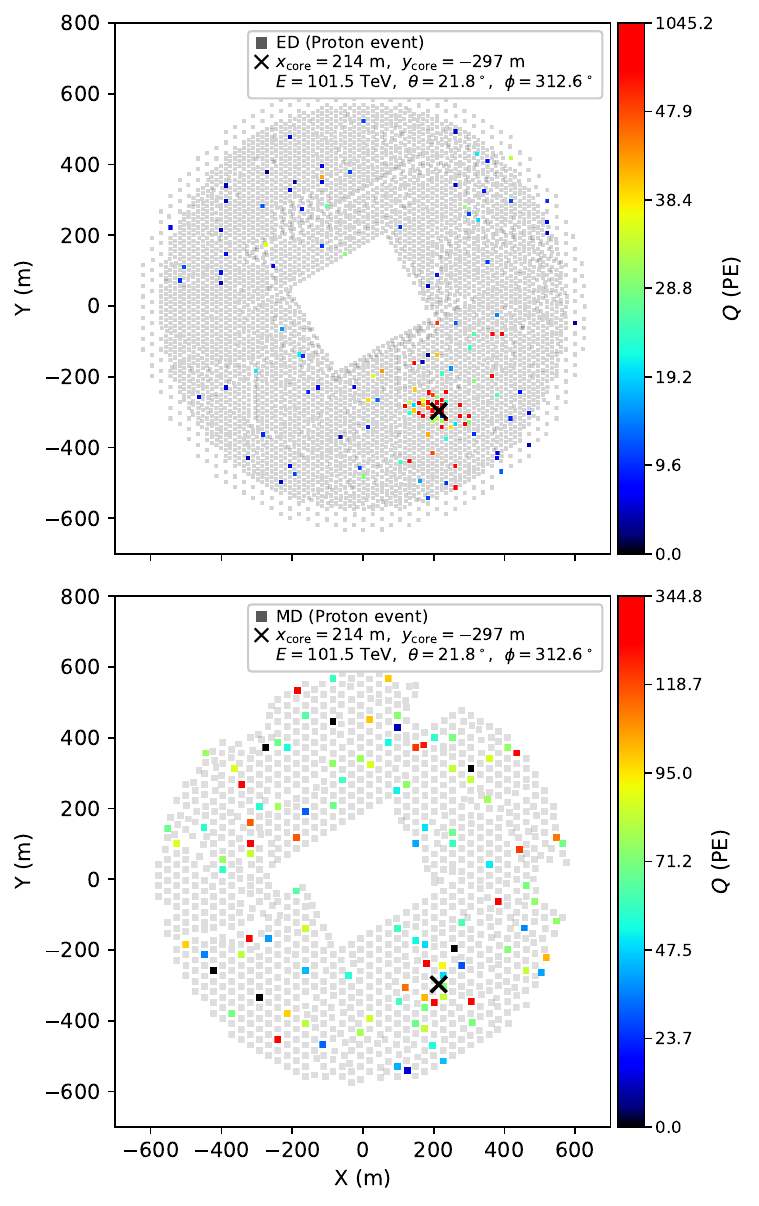}}
    \caption{Representative simulated KM2A events: (a) a gamma-ray shower and (b) a proton shower. In each example, the upper panel shows the ED charge distribution and the lower panel shows the MD charge distribution. Marker colors encode the measured charge, and crosses indicate reconstructed shower-core positions. The two showers have similar primary energies, core positions, and incident directions.}
    \label{fig:event_examples}
\end{figure*}

Figure~\ref{fig:event_examples} gives representative simulated gamma-ray and proton events with nearly the same primary energy. For the gamma-ray event, the ED charge is strongly concentrated around the shower core and only sparse MD hits are present. For the proton event, the ED charge near the core is relatively weaker and high-charge MD hits are more prominent. These examples illustrate how the MD measurements enable gamma--hadron discrimination, while direction reconstruction primarily relies on the ED array.

\subsection{Monte Carlo Simulations}
\label{sec:mc}

The air-shower and detector Monte Carlo samples are generated with the standard KM2A simulation chain. Atmospheric shower development is simulated with CORSIKA \cite{Heck1998CORSIKA}. Particles reaching the observation level are then propagated through the KM2A detector simulation based on Geant4 \cite{Agostinelli2003Geant4,Cao2024G4KM2A}, which has been validated against detector and reconstruction observables in experimental data \cite{Cao2024G4KM2A}.

The samples span primary energies from 1~TeV to 10~PeV with a generated differential spectrum proportional to $E^{-2}$. Both gamma-ray and proton showers are generated. Although our primary goal is improved gamma-ray source pointing, proton showers constitute the dominant cosmic-ray background: their reconstructed directions must remain unbiased and are also useful for cosmic-ray anisotropy and Moon-shadow studies.

The simulated zenith-angle range is $0^\circ$--$70^\circ$ with full azimuthal coverage, and shower cores are distributed uniformly in area within a radius of 1000~m around the KM2A array center. These ranges essentially cover the working geometrical range of the KM2A trigger while also extending well beyond the conventional $50^\circ$ source-analysis boundary. The detector simulation records the measured charge $Q$, arrival time $T$, and detector identifier. Detector coordinates $(x,y,z)$ are subsequently obtained by matching the identifier to the fixed KM2A geometry.

\subsection{Conventional Direction Reconstruction}
\label{sec:traditional}

The conventional KM2A direction reconstruction is based on the relative arrival times measured by the ED array. The MD array is optimized for muon measurements and has a poorer timing response, so the standard direction fit uses ED timing information \cite{LHAASOInstrument2022,Aharonian2021KM2A}.

The conventional reconstruction uses the reconstructed shower core together with an initial direction estimate to define the shower-axis geometry. The fired EDs are transformed with respect to this trial shower front, and timing residuals are evaluated after projecting the detector positions onto the corresponding front geometry. An initial planar estimate is first obtained, inconsistent or delayed hits are iteratively suppressed, and the final direction is reconstructed with an approximately conical shower-front model. Schematically, the expected arrival time at detector $i$ can be written as
\begin{equation}
    t_i^{\rm exp}=t_0+\frac{\bm n\cdot\bm r_i}{c}+\frac{\alpha r_i^{\perp}}{c},
    \label{eq:cone}
\end{equation}
where $\bm n$ is the unit vector along the reconstructed shower direction, $\bm r_i$ is the detector position, $r_i^{\perp}$ is the transverse distance from the shower axis, and $\alpha$ parameterizes the conical correction. The fit minimizes a weighted timing residual of the form
\begin{equation}
    \chi^2=\frac{1}{N_{\rm hit}}\sum_i w_i\left(t_i-t_i^{\rm exp}\right)^2,
    \label{eq:chi2}
\end{equation}
where $w_i$ is a fitting weight that downweights or excludes hits outside the appropriate timing-residual window; iterative hit selection further suppresses delayed particles and shower fluctuations \cite{Aharonian2021KM2A}.

The angular reconstruction error is defined by the great-circle separation between the reconstructed and true directions,
\begin{equation}
    \Delta\psi=\arccos\left(\hat{\bm n}_{\rm rec}\cdot\hat{\bm n}_{\rm true}\right),
    \label{eq:angerr}
\end{equation}
and the 68\% containment value, $\Delta\psi_{68}$, is used throughout this work as the angular-resolution metric.

\section{Method and Training Strategy}
\label{sec:method}

The deep-learning reconstruction and the conventional reconstruction start from the same basic ED observables: charge, arrival time, and detector position. Each fired ED is represented by $(Q_i,T_i,x_i,y_i,z_i)$. This common detector information makes the comparison between the two reconstruction strategies direct, although the conventional method subsequently applies its own timing-based hit selection.

Simulation runs are divided into training and independent validation sets in an approximately 4:1 ratio, containing about 2.88 million and 0.71 million gamma-ray events, respectively. All architecture and loss comparisons use a common training setup: 30 epochs, batch size 64, AdamW optimization \cite{Loshchilov2019AdamW}, initial learning rate $2\times10^{-4}$, weight decay $5\times10^{-3}$, and learning-rate reductions by a factor of 0.2 at epochs 16, 24, and 28. The learning rate and weight decay were tuned in preliminary grid searches; the preferred values were very similar for the different architectures, so a common setting was adopted to make the model comparison transparent. The training and validation samples in this section use the full 1~TeV--10~PeV primary-energy range. Since the number of fired EDs varies between events, tokens in each batch are padded to the longest sequence and padding positions are masked. To avoid excessive GPU memory use for the rare events with exceptionally large hit multiplicities, a maximum of 400 ED tokens is applied; this limit accommodates the vast majority of events.

During the optimization study, we find that three technical choices have a particularly large impact on the final performance: the encoder architecture, the loss function, and the input embedding of the detector observables. These three aspects are discussed below.

\subsection{Network Architecture}
\label{sec:architecture}

\begin{figure*}[t!]
    \centering
    \includegraphics[width=0.94\linewidth]{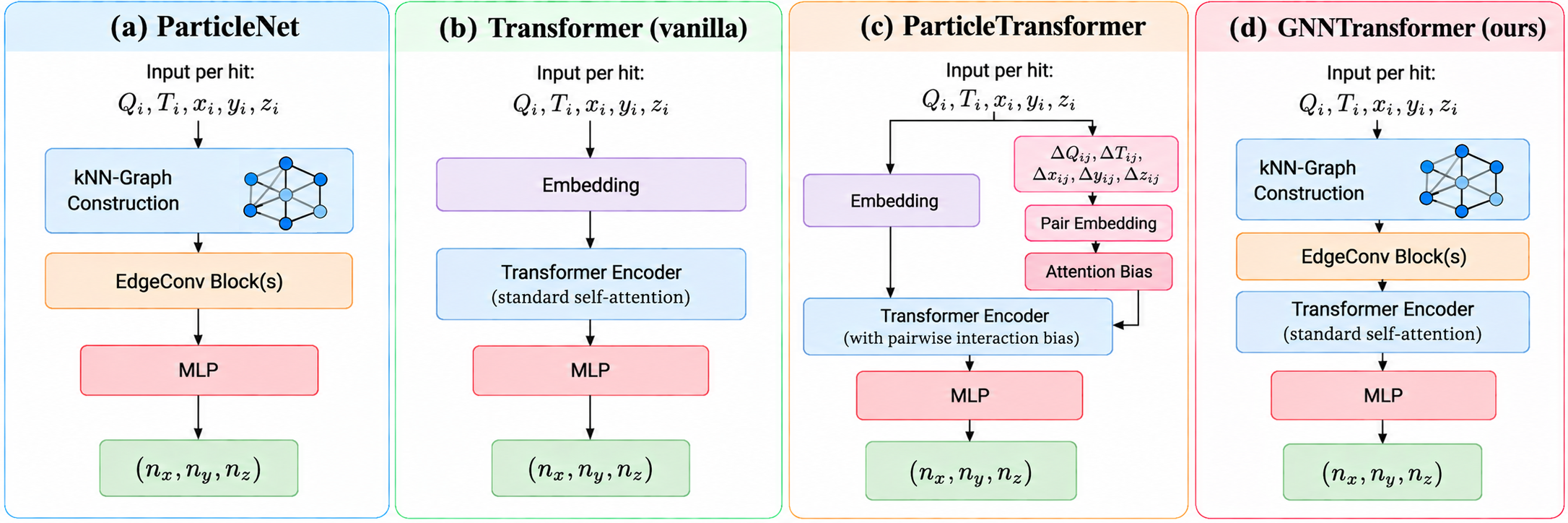}
    \caption{Schematic comparison of the four network architectures considered in this work: ParticleNet, vanilla Transformer, Particle Transformer, and GNNTransformer. ParticleNet and Particle Transformer were originally developed for collider jet tagging \cite{Qu2020ParticleNet,Qu2022ParticleTransformer}: the former uses $k$-nearest-neighbor interactions to capture local patterns, while the latter uses a learned pairwise attention bias. Our GNNTransformer combines a local $k$NN/EdgeConv representation with a Transformer encoder for global shower-front information.}
    \label{fig:architectures}
\end{figure*}

\begin{figure}[t!]
    \centering
    \includegraphics[width=0.98\linewidth]{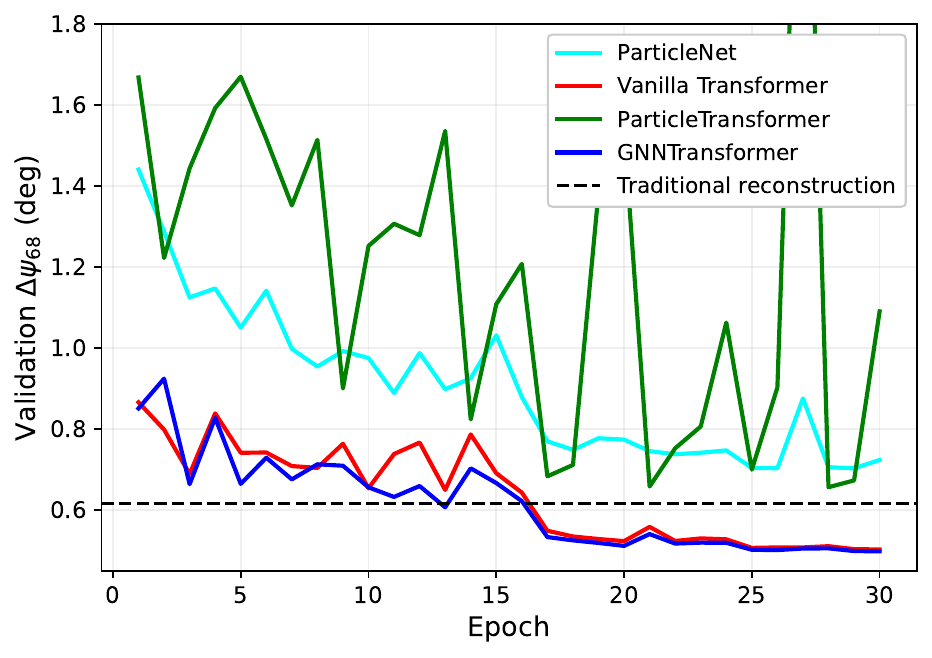}
    \caption{Validation $\Delta\psi_{68}$ as a function of training epoch for the architecture comparison. The dashed horizontal line denotes the conventional KM2A reconstruction, $\Delta\psi_{68}=0.6158^\circ$. The GNNTransformer gives the fastest convergence and the best final angular resolution among the tested architectures.}
    \label{fig:architecture_training}
\end{figure}

We compare four architectures: ParticleNet (PN), Particle Transformer (PT), a vanilla Transformer, and our GNNTransformer, whose structures are illustrated in Fig.~\ref{fig:architectures}. Their validation angular resolutions, evaluated after each training epoch using the 68\% containment angle $\Delta\psi_{68}$, are compared in Fig.~\ref{fig:architecture_training}. The conventional reconstruction provides a reference value of $0.6158^\circ$.

We first test PN, originally developed for collider jet tagging, using its publicly available implementation \cite{Qu2020ParticleNet}. It constructs a $k$-nearest-neighbor ($k$NN) graph and processes nearby hits through edge convolution (EdgeConv) blocks \cite{Wang2019DGCNN}. This local-neighborhood representation is physically motivated for air showers, where neighboring detectors are likely to sample related portions of the same secondary-particle cascade. Nevertheless, PN reaches $\Delta\psi_{68}=0.7033^\circ$, worse than conventional reconstruction. The resulting feature representation may not capture the global coherence of the shower front sufficiently well.

We therefore test PT, another architecture originally designed for jet tagging \cite{Qu2022ParticleTransformer}. PT employs Transformer self-attention with a pairwise attention bias; for KM2A, the original four-momentum features are replaced by detector-hit differences $(\Delta Q,\Delta T,\Delta x,\Delta y,\Delta z)$. Our tests show that training with the original, publicly available PT implementation is highly unstable, with large fluctuations between epochs; even its best observed resolution is poorer than the conventional reference.

We next test a vanilla Transformer \cite{Vaswani2017Transformer} with a carefully designed input embedding, in which detector hits interact through standard global self-attention without the explicit PT pairwise attention bias. It converges to $0.5032^\circ$, already better than conventional reconstruction. This demonstrates that Transformer-based direction regression can be trained effectively under our training setup, including the simulated data, loss function, and optimization hyperparameters.

The vanilla Transformer, however, does not explicitly encode the physical prior that adjacent detectors may record correlated parts of the same shower. We therefore introduce a local $k$NN/EdgeConv feature extractor before the Transformer encoder inspired by PN; the Transformer encoder then models global coherence across the detector array. This GNNTransformer converges faster and reaches $0.4985^\circ$, slightly better than the vanilla Transformer. It gives the best result among the tested architectures. We adopt GNNTransformer for the remainder of the study.

\subsection{Direction Representation and Loss Function}
\label{sec:loss}

Section~\ref{sec:architecture} compared network architectures; here we study the choice of prediction target and loss function. We consider the angular coordinates $(\theta,\phi)$ and the Cartesian unit direction vector $\bm n=(n_x,n_y,n_z)$. For normalized unit-vector predictions, the mean-squared-error (MSE) loss is
\begin{equation}
 L_{\rm MSE}=\frac13\left\|\hat{\bm n}-\bm n\right\|^2
 =\frac23(1-\hat{\bm n}\cdot\bm n),\label{eq:mse}
\end{equation}
where $\hat{\bm n}$ denotes the normalized prediction. For direct prediction of $(\theta,\phi)$, the angular-coordinate MSE is
\begin{equation}
 L_{\rm MSE}^{\rm angle}=\frac12\left[(\hat\theta-\theta)^2+(\hat\phi-\phi)^2\right].\label{eq:mse_angle}
\end{equation}
Here the angular coordinates are expressed in radians. For the cosine loss, predictions are converted to a unit vector if their target is $(\theta,\phi)$, or normalized if the target is Cartesian; the cosine similarity is then evaluated as
\begin{equation}
 L_{\cos}=1-\hat{\bm n}\cdot\bm n.\label{eq:cos}
\end{equation}

\begin{figure}[t!]
    \centering
    \includegraphics[width=0.98\linewidth]{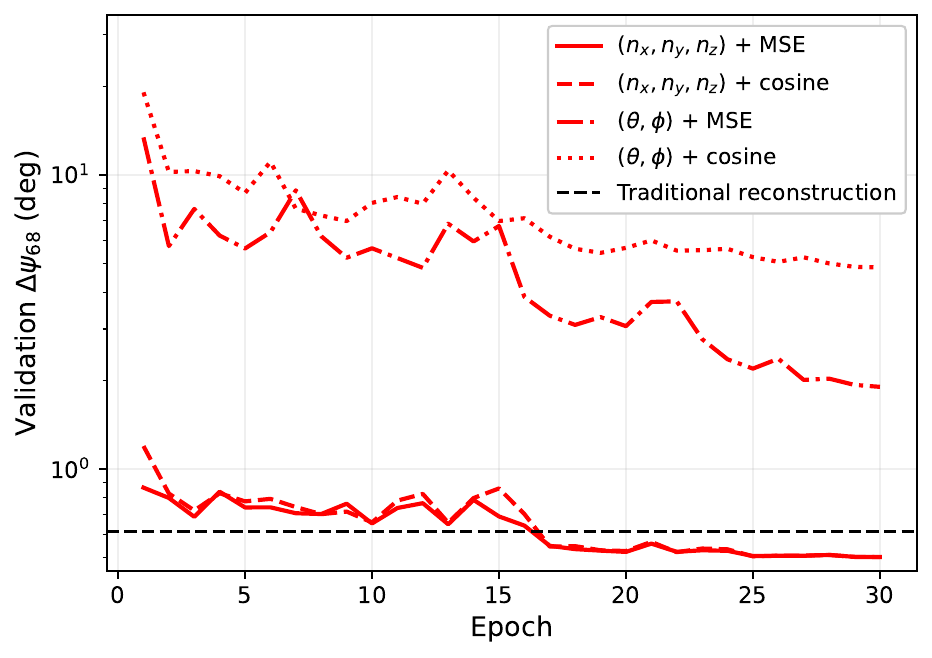}
    \caption{Validation angular resolution for the four combinations of direction target and loss function using the vanilla Transformer. Unit-vector prediction is substantially easier to optimize than direct $(\theta,\phi)$ prediction; for normalized unit vectors, MSE and cosine loss are equivalent up to a constant factor and give nearly identical curves.}
    \label{fig:loss}
\end{figure}

For a controlled comparison we use the same vanilla Transformer for all four choices; the validation curves are shown in Fig.~\ref{fig:loss}. Predicting a unit vector converges much more reliably than predicting $(\theta,\phi)$ under either loss. The periodicity of $\phi$ over $2\pi$ may complicate early optimization of direct angular regression, whereas normalized Cartesian vectors have no such angular discontinuity. For direct angular prediction, MSE also converges more effectively than cosine loss in these tests. For normalized unit vectors, Eqs.~\eqref{eq:mse} and \eqref{eq:cos} show that the losses differ only by a constant factor $2/3$ and approach nearly identical final performance. Based on these controlled comparison results, we adopt $(n_x,n_y,n_z)$ prediction with MSE loss for the final model.

\subsection{Embedding and Pairwise Interaction}
\label{sec:embedding}

\begin{figure}[t!]
    \centering
    \includegraphics[width=0.98\linewidth]{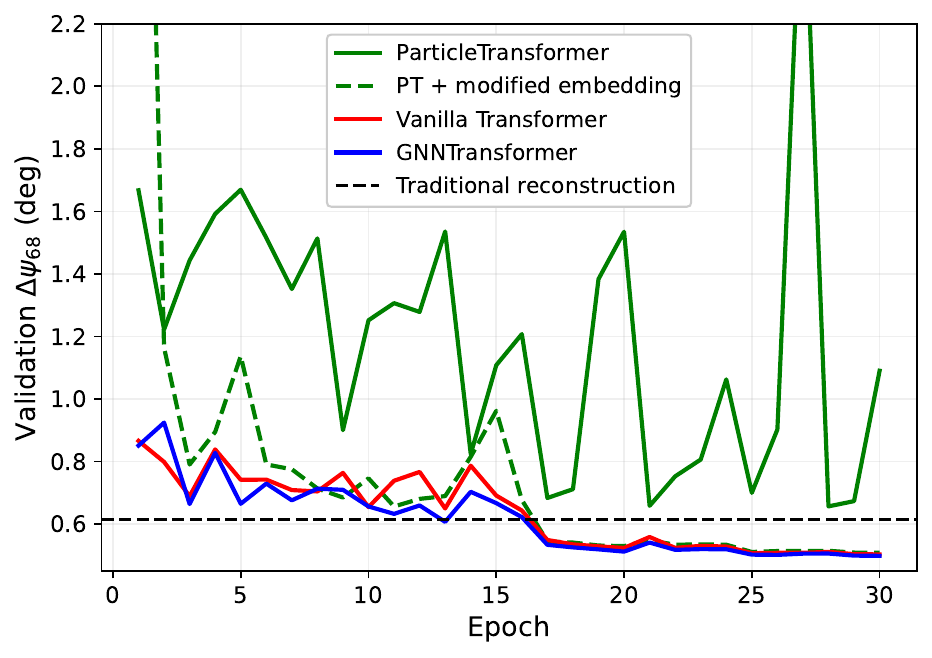}
    \caption{Effect of the input embedding and pairwise interaction on the validation angular resolution. Reordering the PT embedding to Linear--LN--GELU greatly improves convergence stability and yields a final resolution of $0.5086^\circ$. The otherwise matched vanilla Transformer reaches $0.5032^\circ$, showing that the explicit pairwise attention bias is not beneficial for this task. The GNNTransformer converges fastest and achieves the best final angular resolution among the compared configurations.}
    \label{fig:embedding}
\end{figure}

The ordering of operations in the input embedding layer has a substantial impact on Transformer-based direction reconstruction. The original PT embedding first applies layer normalization (LN) \cite{Ba2016LayerNorm}, followed by a linear projection and Gaussian error linear unit (GELU) activation \cite{Hendrycks2016GELU}:
\begin{equation}
 \mathrm{LN}\rightarrow\mathrm{Linear}\rightarrow\mathrm{GELU}.
\end{equation}
For KM2A detector inputs, we instead use
\begin{equation}
 (Q,T,x,y,z)\rightarrow\mathrm{Linear}\rightarrow\mathrm{LN}\rightarrow\mathrm{GELU}.
 \label{eq:embedding}
\end{equation}
We find that this reordering strongly improves the convergence of Transformer-based models for our task. In particular, since the original PT is unstable in Sec.~\ref{sec:architecture}, Fig.~\ref{fig:embedding} tests PT with the revised embedding, matched to that of the vanilla Transformer.

The modified PT shows considerably more stable convergence and achieves $\Delta\psi_{68}=0.5086^\circ$, compared with $0.5032^\circ$ for the vanilla Transformer. Since the two otherwise matched architectures differ mainly in the use of a pairwise attention bias, these results suggest that the collider-inspired bias is not necessary for KM2A direction regression. By contrast, GNNTransformer uses $k$NN-based local feature extraction before global Transformer attention and achieves $0.4985^\circ$, the lowest validation value as well as the fastest convergence in this comparison.

\section{Results and Discussion}
\label{sec:evaluation}

Section~\ref{sec:method} compares the model architecture, direction target and loss function, and input embedding under a common training setup. After all training choices are fixed, we extend the training of the final GNNTransformer until its angular-resolution performance is fully converged. The resulting model is used for all evaluations below.

\subsection{Energy and Zenith-Angle Dependence}
\label{sec:energy_zenith}

Section~\ref{sec:method} compared architectures and training choices on the full validation sample. Since conventional angular reconstruction is known to depend on both energy and zenith angle \cite{Aharonian2021KM2A,Cao2024FullArray}, we now evaluate the same dependences for the final artificial intelligence (AI) model.

\begin{figure*}[t!]
    \centering
    \subfloat[]{\includegraphics[width=0.58\linewidth]{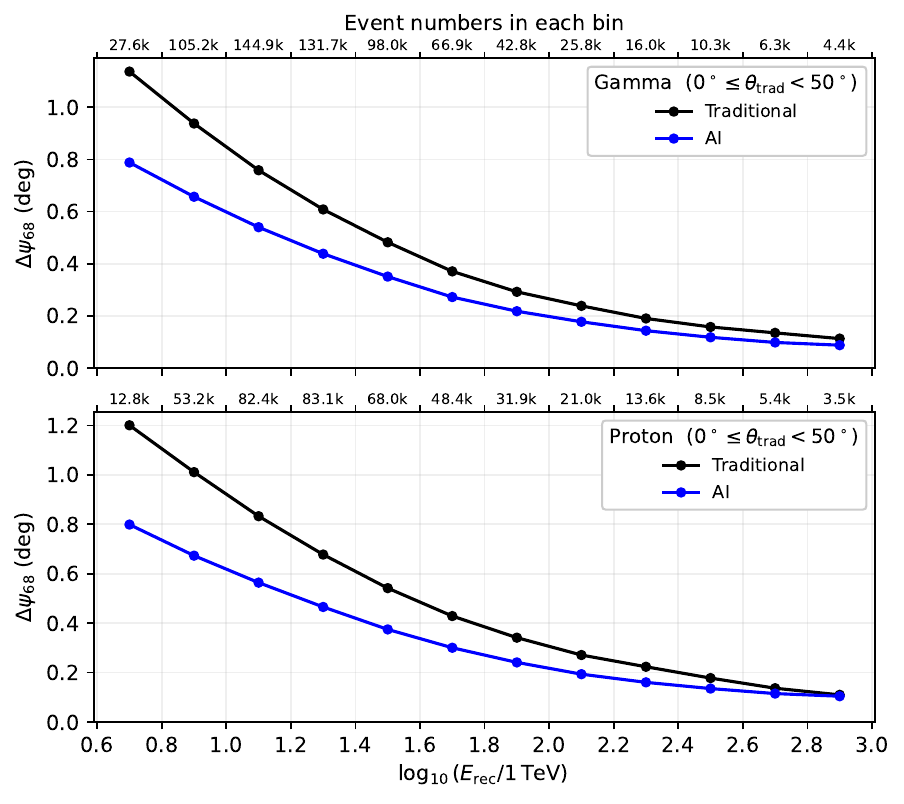}}\\[-1mm]
    \subfloat[]{\includegraphics[width=0.485\linewidth]{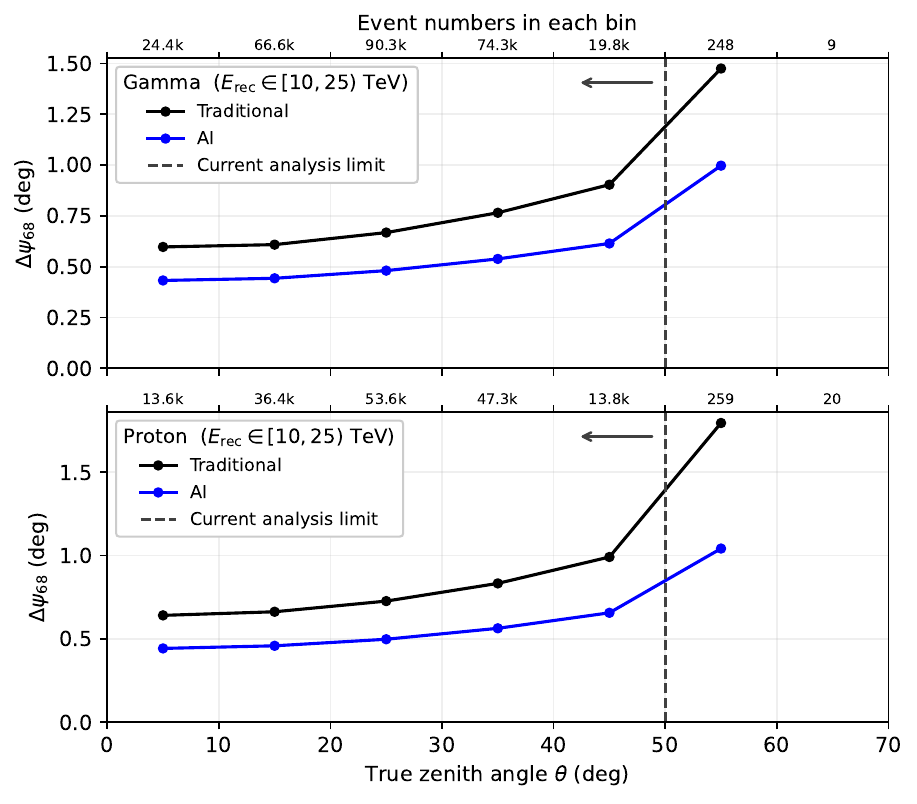}}\hspace{0.006\linewidth}%
    \subfloat[]{\includegraphics[width=0.485\linewidth]{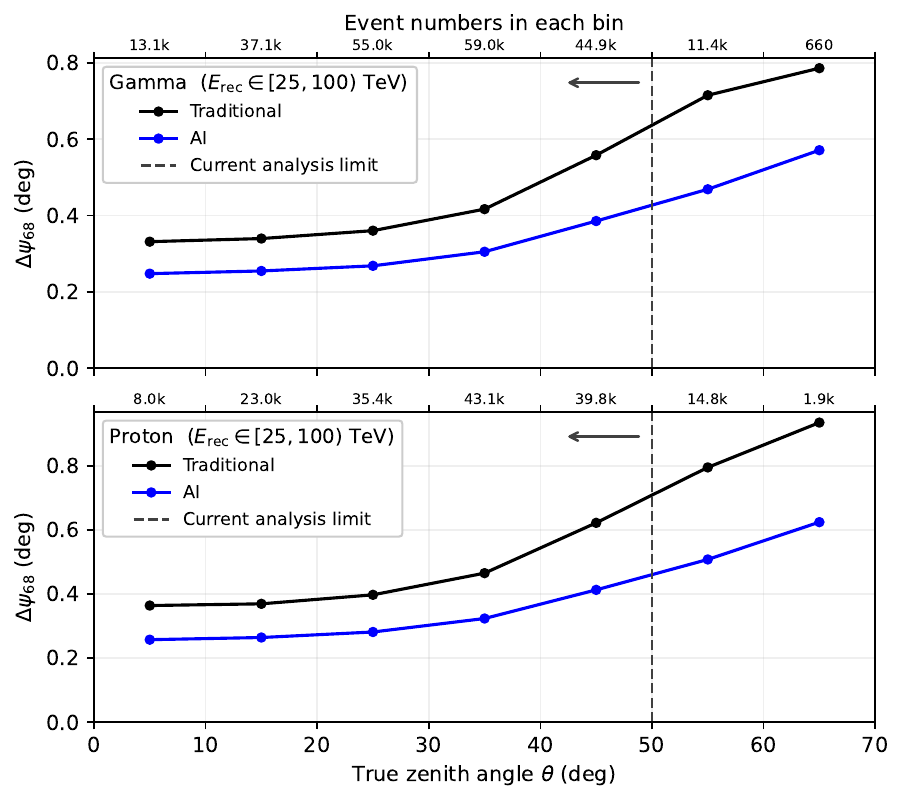}}
    \caption{Angular-resolution performance of the final GNNTransformer compared with the conventional KM2A reconstruction. Panel (a) shows the dependence on reconstructed energy for gamma-ray and proton showers after the standard experimental event selections, including $\theta_{\rm trad}<50^\circ$; the numbers above the panels indicate the number of selected validation events in each bin. Panels (b) and (c) show the dependence on true zenith angle in the 10--25 and 25--100~TeV reconstructed-energy intervals, respectively. The vertical reference line indicates the current $50^\circ$ analysis boundary; it is shown for comparison but is not applied as a cut in panels (b) and (c).}
    \label{fig:performance}
\end{figure*}

Figure~\ref{fig:performance}(a) shows angular resolution versus reconstructed energy after standard experimental event-quality cuts, including the conventional reconstructed-zenith selection $\theta_{\rm trad}<50^\circ$. The studied range is 4--1000~TeV; we use reconstructed energy because it is available in experimental source analyses. Gamma-ray resolution improves from $1.1364^\circ$ to $0.7881^\circ$ in the lowest bin, a 30.6\% reduction, and from $0.1136^\circ$ to $0.0885^\circ$ in the highest bin, a 22.1\% reduction. Although training used gamma rays alone, the model also generalizes directly to proton showers, the dominant cosmic-ray background: their resolution improves from $1.2004^\circ$ to $0.7988^\circ$ in the lowest bin (33.5\%), and from $0.1101^\circ$ to $0.1047^\circ$ in the highest bin (4.9\%). Although our initial aim is improved gamma-ray source analysis, better proton pointing is also valuable for cosmic-ray anisotropy and Moon-shadow observations \cite{LHAASO2026Anisotropy,LHAASO2025MoonShadow}.

At fixed energy, the effective number of detector hits decreases as the zenith angle grows, so higher-energy showers are more likely to meet the trigger and selection requirements at large zenith angles. To disentangle the zenith-angle dependence from the strong energy dependence, Figs.~\ref{fig:performance}(b) and \ref{fig:performance}(c) examine the two reconstructed-energy intervals, 10--25 and 25--100~TeV, respectively, following the energy partition explicitly adopted in the KM2A Crab Nebula performance study \cite{Aharonian2021KM2A}. These plots use the true zenith angle for binning and do not apply the standard $50^\circ$ reconstructed-zenith cut.

For 10--25~TeV gamma rays, the angular resolution improves from $0.5971^\circ$ to $0.4321^\circ$ in the $0^\circ$--$10^\circ$ zenith-angle bin, and from $1.4751^\circ$ to $0.9972^\circ$ in the $50^\circ$--$60^\circ$ bin. The corresponding proton resolutions improve from $0.6407^\circ$ to $0.4423^\circ$ and from $1.7955^\circ$ to $1.0418^\circ$, respectively. These improvements remain substantial at zenith angles of $50^\circ$--$60^\circ$. However, Fig.~\ref{fig:performance}(b) contains only 248 selected gamma-ray and 259 selected proton validation events in this outer bin, compared with 19,818 and 13,761 in the $40^\circ$--$50^\circ$ bin. The very small number of events surviving beyond a zenith angle of $50^\circ$ limits the feasibility of extending source analysis at these energies.

For 25--100~TeV gamma rays, the resolution improves from $0.3316^\circ$ to $0.2479^\circ$ in the $0^\circ$--$10^\circ$ zenith-angle bin and from $0.7151^\circ$ to $0.4689^\circ$ in the $50^\circ$--$60^\circ$ bin. The corresponding proton resolutions improve from $0.3637^\circ$ to $0.2572^\circ$ and from $0.7947^\circ$ to $0.5074^\circ$. Figure~\ref{fig:performance}(c) shows 11,382 gamma-ray and 14,841 proton events surviving the selection at zenith angles of $50^\circ$--$60^\circ$. Remarkably, the AI resolution in this range is better than that of conventional reconstruction in the $40^\circ$--$50^\circ$ bin: $0.4689^\circ$ versus $0.5581^\circ$ for gamma rays and $0.5074^\circ$ versus $0.6217^\circ$ for protons. Thus the AI reconstruction offers the potential to extend the current source-analysis zenith-angle boundary from $50^\circ$ to $60^\circ$ in this higher-energy band.

\subsection{Directional Bias Check}
\label{sec:bias}

The preceding angular-resolution analysis uses the nonnegative great-circle angular separation and therefore cannot by itself test for a preferred displacement direction. To assess directional bias we resolve the error into signed zenith and azimuthal components. For a small angular displacement, the two local tangent-plane components are
\begin{equation}
    \Delta\theta=\theta_{\rm rec}-\theta_{\rm true},
    \label{eq:dtheta_bias}
\end{equation}
and
\begin{equation}
    \Delta\phi_{\rm sky}=\sin\theta_{\rm true}\,\Delta\phi,
    \label{eq:dphi_bias}
\end{equation}
where $\Delta\phi=\phi_{\rm rec}-\phi_{\rm true}$ is adjusted in the numerical calculation to lie in $[-\pi,\pi)$. The factor $\sin\theta_{\rm true}$ converts the azimuth-coordinate difference into the corresponding local angular displacement. In the small-angle limit,
\begin{equation}
    \Delta\psi^2\simeq(\Delta\theta)^2+(\Delta\phi_{\rm sky})^2.
\end{equation}

\begin{figure*}[t!]
    \centering
    \subfloat[Gamma-ray MC: Bias check for AI direction]{%
        \begin{minipage}[t]{0.485\linewidth}
            \centering
            \includegraphics[width=\linewidth]{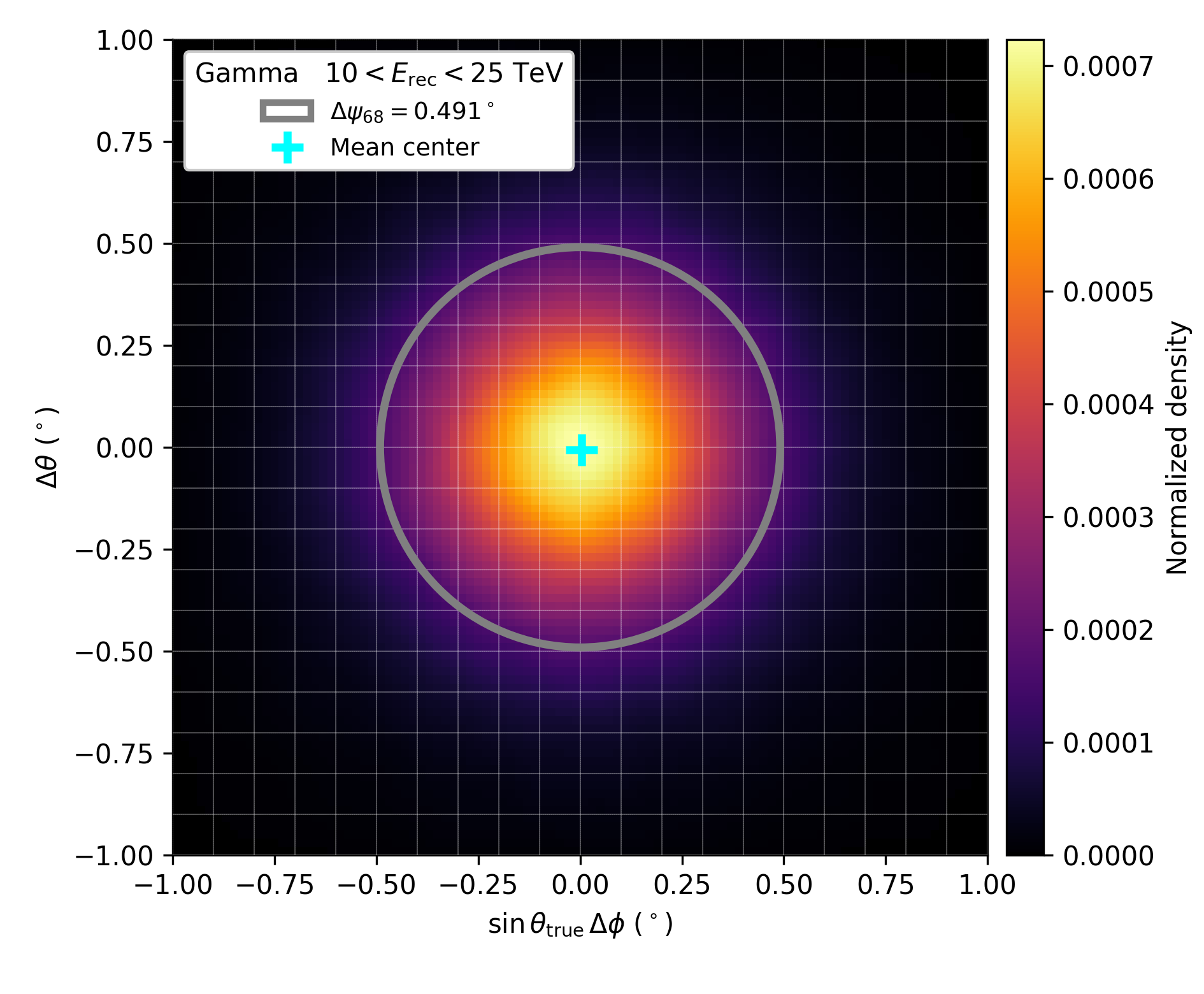}\\[-1.5mm]
            \includegraphics[width=\linewidth]{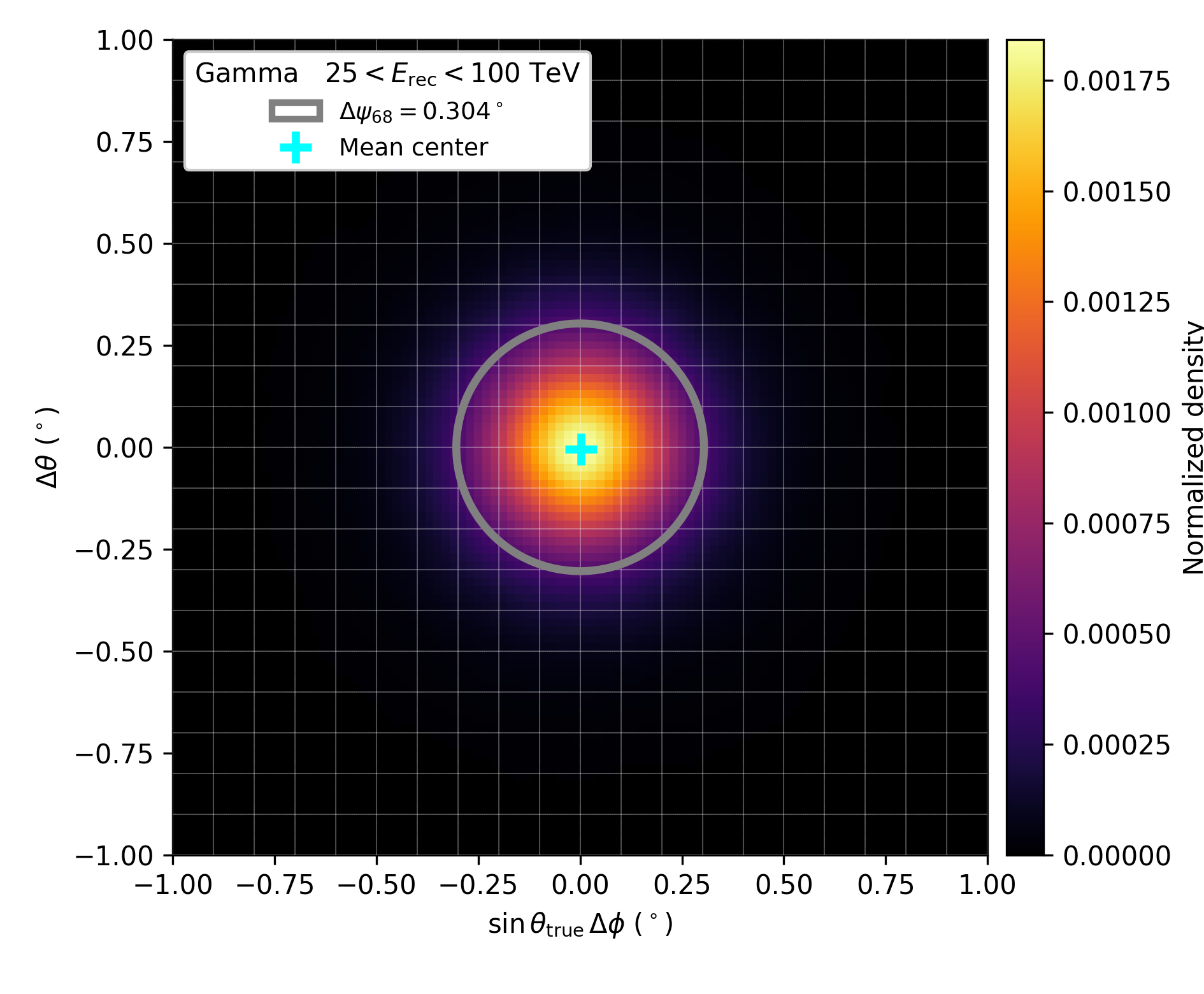}
        \end{minipage}%
    }\hspace{0.006\linewidth}%
    \subfloat[Proton MC: Bias check for AI direction]{%
        \begin{minipage}[t]{0.485\linewidth}
            \centering
            \includegraphics[width=\linewidth]{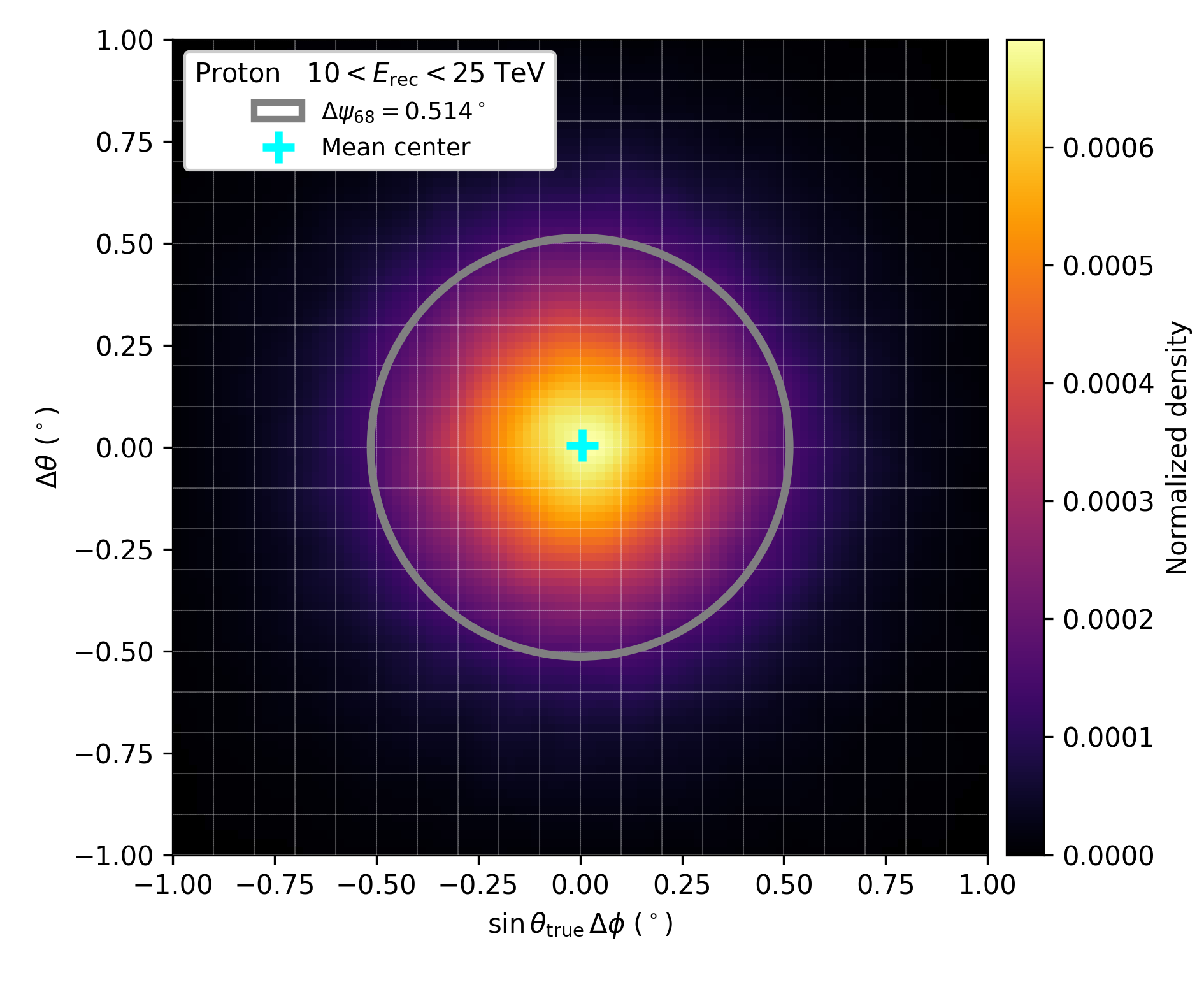}\\[-1.5mm]
            \includegraphics[width=\linewidth]{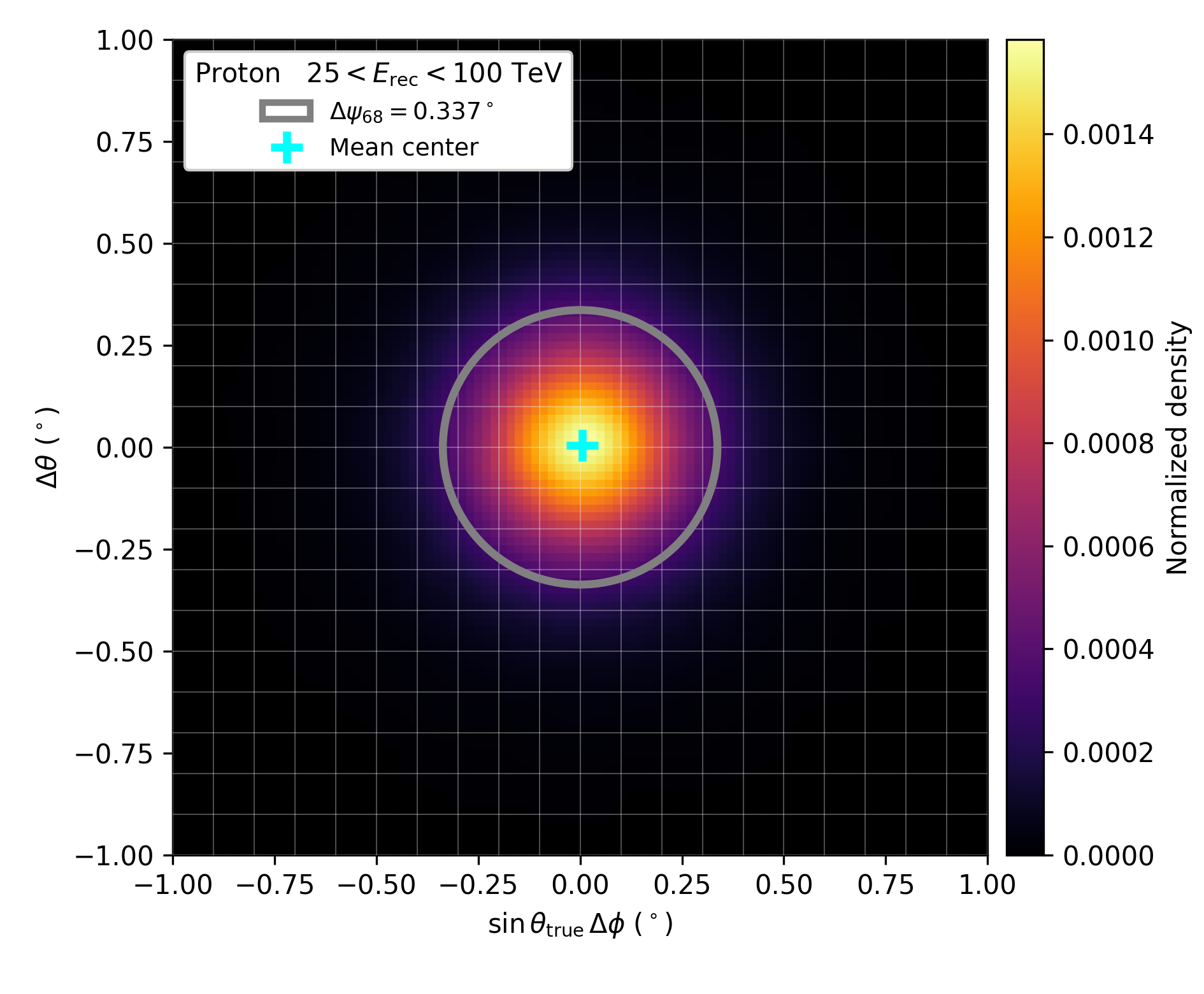}
        \end{minipage}%
    }
    \caption{Two-dimensional signed residual distributions of the AI-reconstructed directions for independent KM2A Monte Carlo validation samples. Panel (a) shows gamma-ray MC and panel (b) shows proton MC; within each panel, the upper and lower plots correspond to $10<E_{\rm rec}<25$~TeV and $25<E_{\rm rec}<100$~TeV, respectively. The vertical and horizontal axes represent $\Delta\theta=\theta_{\rm rec}-\theta_{\rm true}$ and $\Delta\phi_{\rm sky}=\sin\theta_{\rm true}\Delta\phi$. The cyan plus sign marks the weighted mean center, and the gray circle has radius $\Delta\psi_{68}$, obtained from the 68\% containment of the event-level great-circle angular separations. No experimental source events enter these distributions.}
    \label{fig:bias}
\end{figure*}

Figure~\ref{fig:bias} shows the two-dimensional signed AI direction-residual distributions for independent simulated gamma-ray and proton validation events in the two reconstructed-energy intervals defined in Sec.~\ref{sec:energy_zenith}. The left column (a) contains gamma-ray MC events and the right column (b) contains proton MC events; within each column, the upper and lower maps correspond to 10--25 and 25--100~TeV, respectively. The plotted components are $\Delta\theta$ and $\Delta\phi_{\rm sky}$ defined above. These distributions are derived entirely from Monte Carlo validation samples, not from observations of any astrophysical source.

For all four samples, the weighted center of the residual distribution is consistent with the origin. The displacement of the center is approximately $0.005^\circ$ or less in each local direction on the validation sample, far below the KM2A angular resolution in these energy ranges. No significant directional bias is therefore observed for either gamma rays or protons. The cyan plus sign denotes the weighted mean center, and the gray circle in each panel indicates the event-level 68\% containment angle $\Delta\psi_{68}$ computed from the great-circle separation.

\subsection{Relative Point-Source Sensitivity Improvement}\label{sec:sensitivity}

Section~\ref{sec:energy_zenith} demonstrated the energy- and zenith-dependent PSF improvement, and Sec.~\ref{sec:bias} found no appreciable systematic directional bias. We now assess the resulting change in relative point-source sensitivity.

\begin{figure*}[t!]
    \centering
    \subfloat[]{\includegraphics[width=0.78\linewidth]{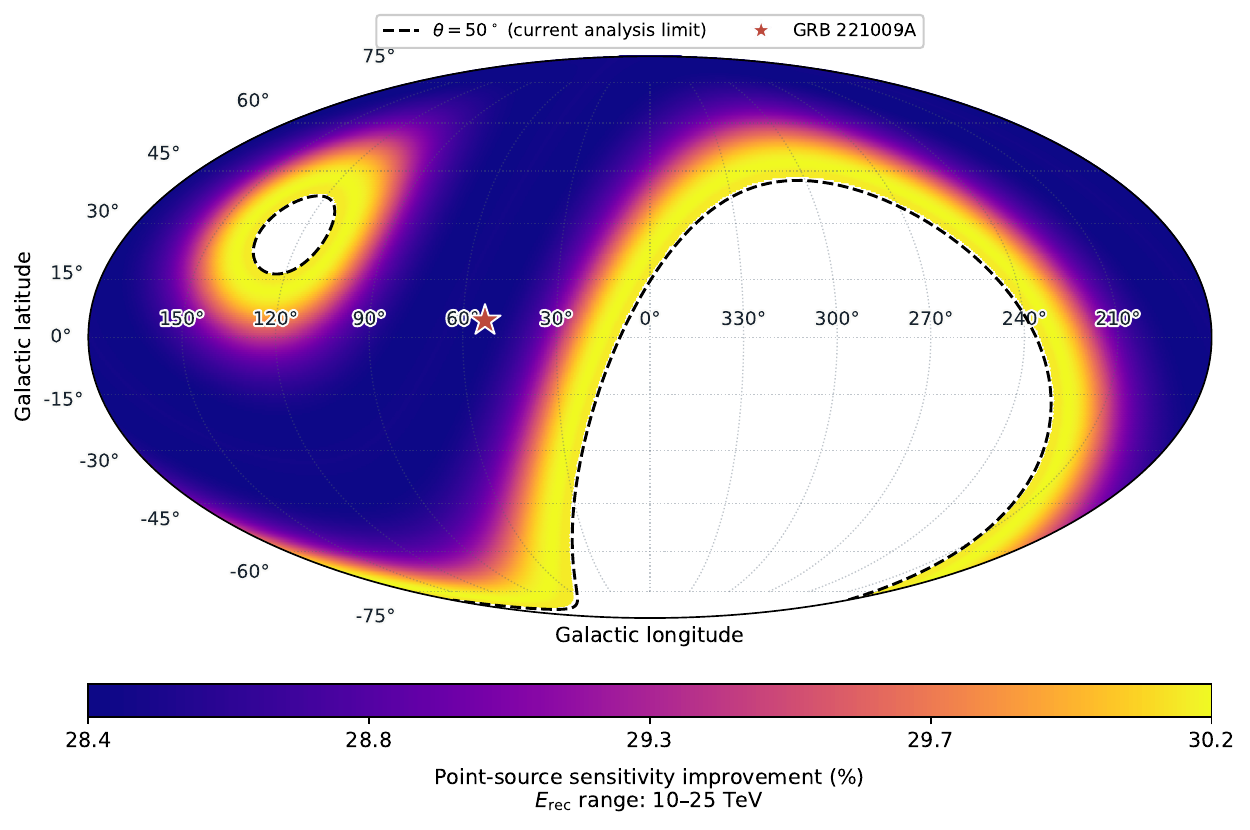}}\\[1mm]
    \subfloat[]{\includegraphics[width=0.78\linewidth]{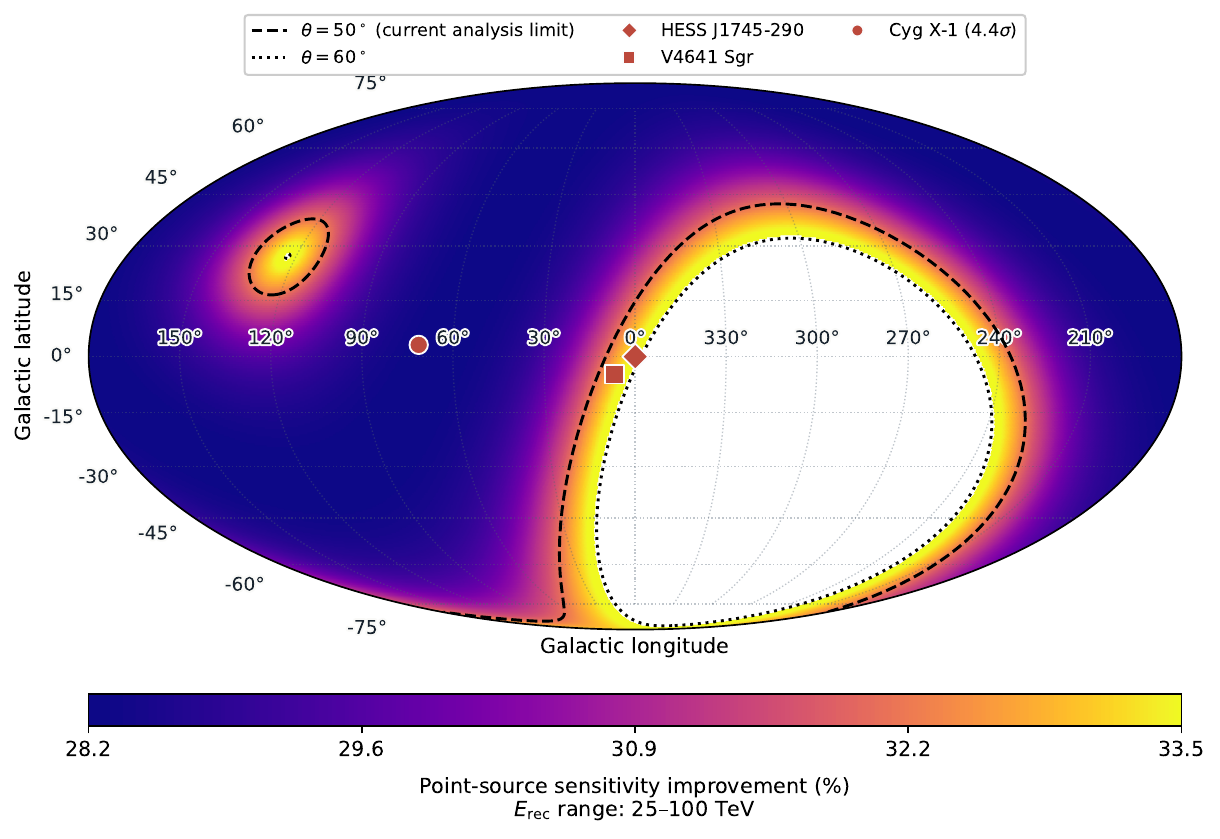}}
    \caption{Estimated relative point-source sensitivity improvement from the Monte Carlo detector response for an assumed $E^{-2.7}$ steady point-source spectrum. Panel (a) shows the 10--25~TeV reconstructed-energy interval and is evaluated up to $\theta=50^\circ$, since the 50--60$^\circ$ event statistics are very small. The marked position of GRB~221009A (BOAT) is only a reference direction: the sensitivity calculation is not a transient-burst analysis. Panel (b) shows the 25--100~TeV band and is evaluated up to $\theta=60^\circ$; the dashed and dotted contours mark the current $50^\circ$ limit and prospective $60^\circ$ limit, respectively. HESS~J1745--290, V4641~Sgr, and Cygnus~X-1 are marked in panel (b), all of which have reported emission extending above 25~TeV.}
    \label{fig:sensitivity}
\end{figure*}

We first construct the detector response using the original CORSIKA shower generation, Geant4-based KM2A detector simulation, and standard reconstruction chain \cite{Heck1998CORSIKA,Cao2024G4KM2A}. Showers were generated over zenith angles of $0^\circ$--$70^\circ$ with shower cores thrown uniformly in area within a 1000~m radius, encompassing the effective triggering footprint for this study. The resulting reconstructed events already encode the trigger acceptance, event selection, and energy migration as functions of reconstructed energy and true zenith angle. The generated-event statistics and simulated thrown area enter through event weights; common normalization factors cancel in the ratio between conventional and AI reconstruction.

Both gamma-ray and proton showers were generated using a convenient $E^{-2}$ primary spectrum. For representative point-source observations, we reweight gamma rays in true energy to $dN/dE\propto E^{-2.7}$ when computing the PSF in each $(E_{\rm rec},\theta)$ response bin. For the charged-particle background, we reweight proton events to the proton component of the H\"orandel poly-gonato spectrum \cite{Horandel2003}; the resulting background surface density is tabulated over the same $(E_{\rm rec},\theta)$ bins. For a source at declination $\delta$, the zenith angle during transit is
\begin{equation}
    \cos\theta(H)=\sin\lambda\sin\delta+\cos\lambda\cos\delta\cos H,
    \label{eq:track}
\end{equation}
where $\lambda=29.36^\circ$ is the latitude of LHAASO and $H$ is the hour angle. In each response bin, the 68\% containment angle defines the integration solid angle
\begin{equation}
    \Omega_{68}=2\pi\left[1-\cos(\Delta\psi_{68})\right].
    \label{eq:omega}
\end{equation}
The expected proton background is then integrated along the source trajectory. Because the comparison keeps the event selection and gamma-ray retention fixed and changes only the direction reconstruction, the background-dominated flux threshold at a fixed significance scales as $\sqrt{B}$ \cite{LiMa1983}. We therefore define
\begin{equation}
    I_{\rm sens}(\delta)=1-\sqrt{\frac{B_{\rm AI}(\delta)}{B_{\rm conv}(\delta)}},
    \label{eq:sens}
\end{equation}
where $I_{\rm sens}$ is the fractional reduction of the minimum detectable point-source flux relative to the conventional reconstruction, and $B_{\rm AI}$ and $B_{\rm conv}$ are the expected proton-background counts inside the corresponding 68\% integration regions. This yields the relative point-source sensitivity improvement without requiring an absolute flux normalization.

The first LHAASO source catalog reports gamma-ray sources separately below and above 25~TeV \cite{Cao2024Catalog}. Following this energy division, Fig.~\ref{fig:sensitivity} presents the predicted relative point-source sensitivity improvement in two representative reconstructed-energy intervals, 10--25 and 25--100~TeV. We first discuss the 25--100~TeV map in Fig.~\ref{fig:sensitivity}(b), for which the event statistics remain sufficient at zenith angles of $50^\circ$--$60^\circ$ (Fig.~\ref{fig:performance}(c)). This map is therefore evaluated out to $60^\circ$, with the current $50^\circ$ analysis boundary and the prospective $60^\circ$ boundary both indicated. The estimated sensitivity improvement is about 28--34\% over the evaluated sky. Extending the zenith-angle range could bring part of the Galactic-center region within reach of source analysis.

The 25--100~TeV map marks three sources with reported emission above 25~TeV. HESS~J1745--290, near the Galactic center, has a spectrum measured by H.E.S.S. extending to approximately 30~TeV \cite{Aharonian2009GC}, although LHAASO has not reported a significant detection of the source. V4641~Sgr has been reported as a high-energy black-hole jet source by HAWC \cite{Alfaro2024V4641}. Its minimum zenith angle at LHAASO is approximately $55^\circ$, beyond the current $50^\circ$ boundary; a dedicated LHAASO analysis including $50^\circ$--$60^\circ$ reported a $10.5\sigma$ detection above 25~TeV \cite{LHAASO2025BlackHoles}. These examples illustrate the scientific potential of extending the source-analysis boundary to $60^\circ$.

Even within the existing $50^\circ$ range, improved directional reconstruction can benefit weak sources. LHAASO reported a $4.4\sigma$ excess above 25~TeV from Cygnus~X-1 \cite{LHAASO2025BlackHoles}. The estimated relative sensitivity improvement of at least about 28\% could potentially help such a weak excess reach the conventional $5\sigma$ discovery threshold. This is a prospective implication of the simulations, not a new significance measurement; confirmation would require a dedicated reanalysis of experimental events.

For the 10--25~TeV map in Fig.~\ref{fig:sensitivity}(a), the event statistics at zenith angles of $50^\circ$--$60^\circ$ are too limited to support an extension of the analysis range, so the map is restricted to $\theta<50^\circ$. The estimated relative sensitivity improvement within this region is about 28--30\%.

In addition to steady sources, KM2A can observe transient gamma-ray emission in this energy range. For example, LHAASO-KM2A detected photons with energies up to approximately 13~TeV from GRB~221009A, the ``brightest of all time'' (BOAT) gamma-ray burst \cite{LHAASO2023GRB221009A}. We mark its position in Fig.~\ref{fig:sensitivity}(a) to illustrate the direction-dependent improvement expected from AI reconstruction at that sky location. Improved pointing is particularly valuable for transient sources, for which only a limited number of events may be available.

The marked sources may not strictly follow the steady point-source and $E^{-2.7}$ spectral assumptions used for the sensitivity maps in Fig.~\ref{fig:sensitivity}, owing to differences in spectra, spatial extent, or time variability. Nevertheless, the maps provide useful approximate references for the expected direction-dependent sensitivity improvement at their sky positions, rather than source-specific significance predictions.

\section{Conclusions}
\label{sec:conclusion}

We developed and systematically evaluated a GNNTransformer for KM2A arrival-direction reconstruction using the same detector observables as conventional reconstruction. Among the architectures tested, it achieved the best validation performance, $\Delta\psi_{68}=0.4985^\circ$, compared with $0.6158^\circ$ for the conventional method in the common model-comparison setup.

With the final model, gamma-ray angular resolution improves by 22.1--30.6\% over reconstructed energies of 4--1000~TeV. The model also generalizes directly to proton showers, improving their angular resolution without additional training. Signed residuals show no appreciable systematic directional bias for either species. Thus the reconstruction can benefit gamma-ray pointing as well as proton-based analyses.

The expected relative point-source sensitivity improves by approximately 28--34\% in the main KM2A source-analysis bands. In particular, sufficient 25--100~TeV event statistics remain at zenith angles of $50^\circ$--$60^\circ$, where AI pointing is markedly better than conventional reconstruction. The improved model therefore offers a possible extension of the current $50^\circ$ analysis limit to $60^\circ$, covering part of the Galactic-center region and enabling further source studies. Even within the present range, improved sensitivity could help weak sources approach discovery significance and reduce the time needed to accumulate statistical evidence.

We hope that the model-comparison and training details presented here provide a useful reference for related EAS reconstruction tasks.

\begin{acknowledgments}
We thank Zhiguo Yao, Yaodong Cheng, Manqi Ruan, Hongkui Lv, Huaxi Chen and Huanying Liu for their kind help.

This work is supported by LHAASO Digital and Intelligent Upgrade Project (No.~2406-000000-04-02-694150), the National Natural Science Foundation of China (Nos.~12261160362, 12393851), and the Department of Science and Technology of Sichuan Province, China (No.~2024NSFJQ0060).
\end{acknowledgments}

\par\vspace{0.8em}
\begin{center}
\textbf{REFERENCES}
\end{center}
\vspace{-0.3em}
\renewcommand{\bibsection}{}
\bibliographystyle{apsrev4-2}
\bibliography{references}

\end{document}